\documentclass[11pt,letterpaper]{article}
\usepackage[margin=1in]{geometry}
\usepackage{amsmath,amssymb,amsthm,amsfonts}
\usepackage{graphicx,booktabs,array,placeins}
\usepackage[authoryear,round]{natbib}
\setcitestyle{citesep={;},aysep={,},yysep={,}}
\usepackage{xurl}
\usepackage{microtype}
\usepackage[hidelinks]{hyperref}
\theoremstyle{plain}
\newtheorem{theorem}{Theorem}
\newtheorem{proposition}{Proposition}
\theoremstyle{definition}
\newtheorem{example}{Example}
\newcommand{\E}{\mathrm{E}}

\newcommand{\Cov}{\mathrm{Cov}}

\makeatletter
\ExplSyntaxOn
\AddToHook{cmd/NAT@parse/after}{
  \int_compare:nNnTF {\exp_after:wN \clist_count:n \NAT@all@names} = {3}
    {\NAT@longnamestrue}{\NAT@longnamesfalse}
}
\ExplSyntaxOff
\makeatother

\hypersetup{pdftitle={Group sequential analysis of pairwise treatment effects under continuing follow-up},pdfauthor={Lu Mao and KyungMann Kim}}
\title{Group sequential analysis of pairwise treatment effects under continuing follow-up}
\IfFileExists{latexml.sty}{\usepackage{latexml}}{\newif\iflatexml\latexmlfalse}
\iflatexml
\author{Lu Mao\\[0.35em]
  \small Department of Biostatistics and Medical Informatics\\
  \small University of Wisconsin--Madison
  \and
  KyungMann Kim\\[0.35em]
  \small Department of Biostatistics and Medical Informatics\\
  \small University of Wisconsin--Madison}
\else
\author{Lu Mao and KyungMann Kim\\[0.35em]
  \small Department of Biostatistics and Medical Informatics\\
  \small University of Wisconsin--Madison\\
  \small \href{mailto:lmao@biostat.wisc.edu}{\texttt{lmao@biostat.wisc.edu}}}
\fi
\date{}
\begin{document}
\maketitle

\begin{abstract}
In generalized pairwise comparisons, treatment effects summarize how a random treated patient fares against a random control under a prespecified clinical rule. With death prioritized over hospitalization, for example, the treated patient may win an interim comparison with fewer admissions but lose later by dying first. Such reversals and changes in estimated censoring weights or state occupation probabilities can invalidate the independent-increments assumption underlying standard group sequential tests.
We develop rigorous interim monitoring strategies for three tests of the null hypothesis that a pairwise treatment effect is zero throughout follow-up. The shared-window test compares each pair over their common follow-up. Two time-restricted tests use a common horizon for all pairs at each look: one estimates net benefit, the difference in win and loss probabilities, by inverse-probability-of-censoring weighting, and the other estimates net win time from Aalen--Johansen state occupation probabilities. Early looks may use shorter horizons to ensure follow-up maturity.
We estimate covariance across looks from within-patient products of influence functions and use it to set stopping boundaries with asymptotic type I error control. In simulations with O'Brien--Fleming-like alpha spending, sequential monitoring had power similar to that of fixed-sample tests. Savings in enrollment and trial duration increased with the treatment effect.
We illustrate the methods in AIDS Clinical Trials Group Study 320 and the TOPCAT heart failure trial. The \textsf{R} package \texttt{gpcseq} implements all three tests.
\end{abstract}


\iflatexml
\noindent\textbf{Correspondence.} Lu Mao, \href{mailto:lmao@biostat.wisc.edu}{\texttt{lmao@biostat.wisc.edu}}.
\fi

\section{Introduction}
Clinical trials in chronic disease often ask whether treatment prolongs life and reduces hospitalizations. The TOPCAT trial, for example, randomized patients with symptomatic heart failure and a left ventricular ejection fraction of at least 45\% to spironolactone or placebo. The primary endpoint was a composite of cardiovascular death, aborted cardiac arrest, or hospitalization for heart failure. Enrollment spanned more than five years, and follow-up continued for more than a year after enrollment closed \citep{shah2013topcat,pitt2014topcat}. In a trial of this length, interim monitoring allows investigators to act on emerging evidence while some patients remain under follow-up and others have been lost to follow-up.

In a single-analysis setting, generalized pairwise comparisons (GPC) assess hierarchical composite endpoints by comparing every treated patient with every control on the prioritized outcomes in turn \citep{buyse2025}. In TOPCAT, we can prioritize all-cause death over time to first heart-failure hospitalization. Net benefit then takes the difference between the treatment and control win probabilities, and the win ratio divides the first by the second \citep{buyse2010,pocock2012}. Alternatively, net win time quantifies the average time the treated patient spends in a better state than the control patient minus the average time spent in a worse state \citep{mao2023,troendle2024,patel2026}.

With continuing follow-up, a pairwise comparison can reverse even after enrollment closes, complicating interim analysis. Suppose both patients are alive at an interim look and only the patient on placebo has been hospitalized for heart failure. The patient on spironolactone wins, but the win becomes a loss if that patient dies first by a later interim look. A tie can likewise turn into a win or a loss. Stopping boundaries depend on the correlations among statistics computed from these evolving histories. Standard boundaries assume independent increments, so the information at each look determines these correlations through the canonical covariance structure \citep{jennison_turnbull2000}. Efficient estimators of a common effect have this structure under standard conditions \citep{scharfstein1997}. Assuming it for other statistics can misstate the type I error \citep{kim_tsiatis2020,tsiatis_davidian2025}.

When each patient contributes a single outcome that does not change once observed, GPC statistics do have the canonical covariance structure. In their handbook chapter, \citet{schuurhuis2025} derive it for estimates of net benefit as new patients accrue. Related results cover the Mann--Whitney parameter \citep{nowak2022} and win statistics \citep{zhang_wu2024,bergemann_hanson2026}. However, as \citet{schuurhuis2025} note, continuing follow-up can reverse an earlier comparison. Such reversals may induce within-patient correlation between looks that the canonical structure does not capture. \citet{schoenfeld2022} allow for such reversals by rescoring each pair at each look and using the estimated covariance across looks to set stopping boundaries for the GPC-type Finkelstein--Schoenfeld statistic. 

These procedures cover only shared-window tests. Because each pair is compared over its own shared follow-up, the resulting effect averages over different follow-up times and can depend on the censoring distribution \citep{mao2024,qu2025}. Specifying a common horizon for all pairs gives net benefit and net win time a generalizable effect size 
independent of censoring. Yet interim monitoring of such time-restricted pairwise effects poses new challenges. For net benefit, for example, each look adds newly observable win--loss comparisons and updates the inverse-probability-of-censoring weights (IPCW) applied to earlier comparisons \citep{dong2020}. For net win time, newly observed transitions update the Aalen--Johansen estimates of state occupation probabilities, even for patients who have yet to reach the horizon \citep{glidden2002,mao2023,buhler2025}. The covariance across looks must account for these updates as well as for changes in the pairwise outcomes themselves.

We develop a general framework for interim monitoring of pairwise treatment effects under continuing follow-up, covering both shared-window and time-restricted tests. For the covariance across looks, we use a robust estimator based on each patient's influence functions at different looks. These contributions account for updated pairwise comparisons and, for the time-restricted tests, re-estimated censoring weights or state probabilities. We use the resulting joint normal approximation to determine the sequential boundaries for a prespecified alpha spending function without assuming independent increments. The tests control type I error asymptotically, including when early looks use shorter horizons chosen to ensure follow-up maturity.

Section~\ref{sec:estimation} defines the pairwise treatment effects targeted by GPC and the three sequential test statistics. Section~\ref{sec:sequential} derives their covariance across looks and constructs stopping boundaries. Section~\ref{sec:simulation} evaluates type I error, power, enrollment, and trial duration in simulations. Section~\ref{sec:application} illustrates the methods in AIDS Clinical Trials Group Study 320 and TOPCAT, and Section~\ref{sec:discussion} discusses extensions.

\section{Pairwise Treatment Effects and Sequential Test Statistics}\label{sec:estimation}
We first define the pairwise treatment effects and the null hypothesis (Section~\ref{sec:effects}) and the data available at each look (Section~\ref{sec:observation}). We then construct the shared-window test, which compares each pair over its common follow-up (Section~\ref{sec:shared}), and two tests at a common horizon, for net benefit and net win time (Section~\ref{sec:ipcw}), whose horizons may lengthen across looks (Section~\ref{sec:tau_k_choice}).

\subsection{Pairwise Treatment Effects over Time}\label{sec:effects}
Let $\mathcal H_a(t)$ denote the clinical history through follow-up time $t$ of a patient in arm $a$, where $a=1$ for treatment and $a=0$ for control. For example, let $D_a$ denote time to death, $N_a(t)$ the number of hospitalizations by $t$, and $B_a(t)$ the biomarker value at $t$ while alive. The history then contains the survival record and the two trajectories while alive:
\begin{equation}\label{eq:outcome_running}
    \mathcal H_a(t)=\left\{D_a\wedge t,\, I(D_a\leq t),\, N_a(s),\, B_a(s):\; 0\le s\le t\wedge D_a\right\}, 
\end{equation}
where $x\wedge y=\min(x,y)$.
For a biomarker measured at scheduled visits, its history consists of the visit times and their corresponding values through $t$ before death.

Alternatively, survival and recurrent hospitalization can be synthesized into a multistate process with living states $0,1,\ldots$ for the number of hospitalizations and an absorbing state $\infty$ for death. To retain a biomarker trajectory as well, we can include its value in the living state:
\[
 Y_a(t)=
 \begin{cases}
 \{N_a(t), B_a(t)\}, & t<D_a,\\
 \infty, & t\ge D_a,
 \end{cases}
 \quad\mbox{and equivalently, }
 \mathcal H_a(t)=\{Y_a(s):0\le s\le t\}.
\]

For two independent patients, one from each arm, let $h(\mathcal H_1,\mathcal H_0)(t)$ compare their outcomes at follow-up time $t$ according to a prespecified clinical rule $h$. This contrast is a function only of $\mathcal H_1(t)$ and $\mathcal H_0(t)$. For each $t\ge0$, specify a finite measure $\nu$ on $[0,t]$ to weight these comparisons and define the pairwise treatment effect through $t$ as
\begin{equation}\label{eq:target}
 \theta(t)=\int_0^t \E\{h(\mathcal H_1,\mathcal H_0)(s)\}\,\mathrm{d}\nu(s).
\end{equation}

\begin{example}[Net benefit and win odds/ratio]\label{ex:win-loss}
If $h(\cdot,\cdot)(t)$ compares cumulative histories through $t$, take
$\nu=\delta_t$, the unit point mass at $t$. Then,
$\theta(t)=\E\{h(\mathcal H_1,\mathcal H_0)(t)\}$.
For example, we can compare the outcomes in \eqref{eq:outcome_running} by survival,
then hospitalization count, and then the last biomarker value, as in standard
win--loss comparisons \citep{buyse2010,pocock2012,mao2024}. The indicator
that patient $a$ wins by $t$ is
\[
\begin{aligned}
 \mathcal W(\mathcal H_a,\mathcal H_{1-a})(t)
 &=\underbrace{I(D_{1-a}<D_a,\ D_{1-a}\leq t)}_{\text{win on longer survival}}
   +\underbrace{I\{D_0\wedge D_1>t,\ N_a(t)<N_{1-a}(t)\}}_{\text{win on fewer hospitalizations}}\\
 &\quad+\underbrace{I\{D_0\wedge D_1>t,\ N_a(t)=N_{1-a}(t),\
 B_{1-a}(t)-B_a(t)>b_0\}}_{\text{win on lower biomarker by a margin}}.
\end{aligned}
\]
Here, $B_a(t)$ is the last biomarker value recorded by $t$, and $b_0\ge0$ is a prespecified margin.
Taking
\begin{equation}\label{eq:win-loss}
 h(\mathcal H_1,\mathcal H_0)(t)
 =\mathcal W(\mathcal H_1,\mathcal H_0)(t)
 -\mathcal W(\mathcal H_0,\mathcal H_1)(t),
 \qquad \nu=\delta_t,
\end{equation}
gives the net treatment benefit $\theta(t)=p_W(t)-p_L(t)$
\citep{buyse2010}, where $p_W(t)$ and $p_L(t)$ are the treatment
win and loss probabilities by $t$. Their ratio gives the time-restricted
win ratio \citep{mao2024,qu2025}; splitting ties equally gives the win
odds $\{1+\theta(t)\}/\{1-\theta(t)\}$ \citep{brunner2021}.

The win rule may vary by application. For the shared-window argument in
Section~\ref{sec:shared} to go through, we require only that survival be
prioritized such that the win status is settled
by the first death, as in condition~(A3) of \citet{mao_wang2021}:
\begin{equation}\label{eq:survival-priority}
 \mathcal W(\mathcal H_a,\mathcal H_{1-a})(t)
 =\mathcal W(\mathcal H_a,\mathcal H_{1-a})(t\wedge D_1\wedge D_0).
\end{equation}
\end{example}

\begin{example}[Net win time]\label{ex:win-time}
For net win time, let $h(\cdot,\cdot)(s)$ compare the states occupied \emph{at}
time $s$. To accumulate time in the more favorable state through $t$, take
$\nu$ to be Lebesgue measure on $[0,t]$ in \eqref{eq:target}. Write $y\succ y'$ if state $y$ is more
favorable than state $y'$, and set
\begin{equation}\label{eq:win-time}
 h(\mathcal H_1,\mathcal H_0)(s)
 = I\{Y_1(s)\succ Y_0(s)\}-I\{Y_0(s)\succ Y_1(s)\},\qquad \mathrm{d}\nu(s)=\mathrm{d}s.
\end{equation}
Then, $\theta(t)$ becomes the
restricted mean time in favor of treatment \citep[RMT-IF;][]{mao2023,troendle2024,fang2026}:
\begin{equation}\label{eq:rmtif}
     \theta(t)=\E\Bigg[
 \underbrace{\int_0^t I\{Y_1(s)\succ Y_0(s)\}\,\mathrm{d}s}_{\text{win time}}
 -
 \underbrace{\int_0^t I\{Y_0(s)\succ Y_1(s)\}\,\mathrm{d}s}_{\text{loss time}}
 \Bigg],
\end{equation}
that is, the average time gained by the treatment in a more favorable state
by time $t$.
\end{example}

Throughout, we consider the null hypothesis
\begin{equation}\label{eq:null}
  H_0:\quad \theta(t)=0\quad\text{for all }t\ge0,
\end{equation}
where $\theta(t)$ depends on the contrast function $h$ and the weight
measure $\nu$ chosen for the specific application, such as in Examples
\ref{ex:win-loss} and \ref{ex:win-time}. We call $\theta(\cdot)$ the ``testand'', the quantity being tested---by analogy with the \emph{estimand} as the quantity being estimated. Stating $H_0$ through the testand makes transparent what is being tested: a specific effect rather than a generic difference between the arm-specific outcome distributions.

\subsection{Observed Data at Each Look}\label{sec:observation}
For a generic patient in arm $a$, let $C_a$ denote the censoring time, that is,
the time from entry to dropout or planned study termination, whichever comes
first. Let $E_a$ denote the calendar time the patient enters the study.
Let $0<u_1<\cdots<u_K$ denote the calendar times of the analyses, with interim
looks at $u_1,\ldots,u_{K-1}$ and the final analysis at $u_K$. Throughout,
$u$ denotes calendar time from trial start and $t$ denotes follow-up time from
patient entry.

At look $k$, let $R_{ak}=I(E_a\le u_k)$ indicate whether the patient has
enrolled. The potential censoring time at the look is thus
$C_{ak}=C_a\wedge(u_k-E_a)$ for an
enrolled patient. Before enrollment, set $C_{ak}=0$ and omit the patient from the analysis.
Under the assumption that
\begin{equation}\label{eq:independence}
 \mathcal H_a\mathrel{\perp\!\!\!\perp}(E_a,C_a),
\end{equation}
it follows that $\mathcal H_a\mathrel{\perp\!\!\!\perp}(R_{ak},C_{ak})$
for every $k$, since $R_{ak}$ and $C_{ak}$ depend only on entry and censoring.
As a result, those who have been enrolled and under follow-up
comprise a representative sample of each arm, a key condition
for the validity of interim analyses.

Over the entire study, the observed follow-up is $X_a=D_a\wedge C_a$, with death
indicator $\Delta_a=I(D_a\le C_a)$;
if no terminal event occurs, set $D_a=\infty$ and thus $\Delta_a\equiv 0$.
The patient's record is
$O_a=\{E_a,X_a,\Delta_a,\mathcal H_a(X_a)\}$. At look $k$, an enrolled
patient has been followed only through $X_{ak}=D_a\wedge C_{ak}$, so the
available record is
\[
 O_{ak}=\{E_a,X_{ak},\Delta_{ak},\mathcal H_a(X_{ak})\},
 \qquad \Delta_{ak}=I(D_a\le C_{ak}).
\]
Thus, at look $k$, the observed sample in arm $a$ and its size are
\begin{equation}\label{eq:obs_k}
 \{O_{aki}:R_{aki}=1,\ i=1,\ldots,n_a\},\qquad
 n_{ak}=\sum_{i=1}^{n_a}R_{aki},
\end{equation}
respectively.
Hereafter, we use the subscript $i$ or $j$ to index patients
within an arm.
Conditional on the enrollment indicators, these $n_{ak}$ records are
independent draws from the distribution of $O_{ak}$ among enrolled
patients. 

At an interim look, follow-up may be too short to estimate $\theta(t)$ in
\eqref{eq:target} at the time $t$ of interest. A simple approach compares
each pair through the shorter of the two patients' observed follow-up times,
the longest window over which both are observed.
The resulting effect averages over these shared windows and may therefore depend on the censoring distribution. A second approach sets a common horizon $\tau_k$ for all pairs at look $k$. At a fixed horizon, $\theta(\tau_k)$ has the same interpretation whatever the censoring distribution, but follow-up beyond $\tau_k$ is not used, and
censoring before $\tau_k$ can leave some comparisons unresolved, requiring
adjustment.

\subsection{Shared-Window Net Benefit, Win Ratio, and Win Odds}\label{sec:shared}
For shared-window tests, we focus on the survival-prioritized comparison in Example~\ref{ex:win-loss}. 
Here, $\theta(t)=\E\{h(\mathcal H_{1i},\mathcal H_{0j})(t)\}$, so
the null hypothesis $H_0$ in \eqref{eq:null} is equivalent to identical win and loss curves over time, i.e., $p_W(t)=p_L(t)$ for all
$t\ge0$. 

At look $k$, we follow the standard calculation of win statistics
\citep{pocock2012} and compare each enrolled treatment patient $i$ with each
enrolled control patient $j$ through $X_{1ki}\wedge X_{0kj}$, the shorter of
their observed follow-up times. The pair contributes
\[
 J_{kij}=h(\mathcal H_{1i},\mathcal H_{0j})(X_{1ki}\wedge X_{0kj})
 =\begin{cases}
   1, & \text{treatment win},\\
   0, & \text{tie},\\
  -1, & \text{treatment loss}.
 \end{cases}
\]
Average these scores and divide by the estimated standard error, and we obtain
the test statistic at look $k$:
\begin{equation}\label{eq:shared-test}
 U_k=\frac{1}{n_{1k}n_{0k}}\sum_{i:R_{1ki}=1}\sum_{j:R_{0kj}=1}J_{kij},
 \qquad Z_k=\frac{U_k}{\sqrt{\widehat V_{kk}}},
\end{equation}
where $\widehat V_{kk}$ estimates the variance of $U_k$ as described in
Section~\ref{sec:sequential}. Here, $U_k$ is the difference between the
proportions of wins and losses over the shared windows; the ratio of the win proportion to the loss proportion is the
unmatched win ratio of \citet{pocock2012} under the same rule. Splitting ties equally between the two proportions gives the win odds \citep{brunner2021}; both ratios equal one exactly when $U_k=0$. At the next
look, include new pairs and score earlier pairs again using their updated
histories to obtain $U_{k+1}$ and $Z_{k+1}$, as in \citet{schoenfeld2022}.

To see what $U_k$ tests, note that $J_{kij}=h(\mathcal H_{1i},\mathcal H_{0j})(C_{1ki}\wedge C_{0kj})$ by the survival-priority condition \eqref{eq:survival-priority}: a death before the shorter censoring time settles the comparison. The comparison horizon is thus the earlier of the two censoring times, which are independent of the outcomes by \eqref{eq:independence}.
Let $F_k(t)=\Pr(C_{1k}\wedge C_{0k}\le t\mid R_{1k}=R_{0k}=1)$ be the
distribution of the shorter potential follow-up time in an enrolled pair.
We assume that both arms have enrolled patients at each look, so that
$n_{1k}n_{0k}>0$.
\begin{proposition}\label{prop:null}
Under \eqref{eq:independence} and \eqref{eq:survival-priority},
\[
 \E(U_k)=\int_0^\infty\theta(t)\,\mathrm{d}F_k(t)
 \overset{H_0}{=}0,\qquad k=1,\ldots,K.
\]
\end{proposition}
The result follows from survival priority and independent censoring; Web Appendix~B.1 gives the proof. Thus, under a survival-prioritized rule, the shared-window test has the testand $\theta(\cdot)$, although under an alternative the mean of $U_k$ also depends on $F_k(\cdot)$ at look $k$.

\subsection{Testing through a Specified Horizon}\label{sec:ipcw}
At calendar time $u_k$, we set $t=\tau_k$ in \eqref{eq:target} for all
patients, with the choice of $\tau_k$ discussed in Section~\ref{sec:tau_k_choice}. The null in \eqref{eq:null} implies $\theta(\tau_k)=0$
for either example. How we estimate $\theta(\tau_k)$ depends on
whether the contrast compares histories or states.

\subsubsection{Restricted Net Benefit, Win Ratio, and Win Odds}\label{sec:restricted-nb}
In Example~\ref{ex:win-loss}, both patients need only be followed through the
first death in the pair or $\tau_k$, whichever comes first. By survival priority
\eqref{eq:survival-priority}, the signed comparison in \eqref{eq:win-loss} at
$\tau_k$ is determined at $T(\tau_k)=D_1\wedge D_0\wedge\tau_k$. Let $G_{ak}(t)=\Pr(C_{ak}\ge t\mid R_{ak}=1)$, which is consistently
estimated by the Kaplan--Meier estimator $\widehat G_{ak}(t)$ from the
enrolled patients in \eqref{eq:obs_k}, treating censoring as the event and death
as censoring.
Given the two enrolled patients' histories, the probability of observing
both through $T(\tau_k)$ is
$G_{1k}\{T(\tau_k)\}G_{0k}\{T(\tau_k)\}$ by \eqref{eq:independence}.
Weighting the observed score by the reciprocal of this probability gives
\begin{equation}\label{eq:identification}
 \begin{gathered}
 Q_k(O_{1k},O_{0k};\tau_k)=
 \frac{I\{C_{1k}\wedge C_{0k}\ge T(\tau_k)\}\,h(\mathcal H_1,\mathcal H_0)(\tau_k)}
 {G_{1k}\{T(\tau_k)\}G_{0k}\{T(\tau_k)\}},\\
 \mbox{with }\E\{Q_k(O_{1k},O_{0k};\tau_k)\}=\theta(\tau_k).
 \end{gathered}
\end{equation}

For an enrolled pair $(i,j)$, let $\widehat Q_{kij}(\tau_k)$ be
$Q_k(O_{1ki},O_{0kj};\tau_k)$ in \eqref{eq:identification} with 
$G_{ak}$ replaced by $\widehat G_{ak}$. Then, the IPCW estimator and test statistic are
\begin{equation}\label{eq:ipcw}
 \widehat\theta_k(\tau_k)=\frac{1}{n_{1k}n_{0k}}
 \sum_{i:R_{1ki}=1}\sum_{j:R_{0kj}=1}\widehat Q_{kij}(\tau_k),
 \qquad Z_k=\frac{\widehat\theta_k(\tau_k)}{\sqrt{\widehat V_{kk}}},
\end{equation}
where $\widehat V_{kk}$ estimates the variance of $\widehat\theta_k(\tau_k)$
as described in Section~\ref{sec:sequential}.
This extends fixed-sample IPCW analysis \citep{dong2020, cui2025}: at each look, we refit the weights and evaluate the scores at that look's horizon.

Splitting ties equally gives the estimated win odds
$\{1+\widehat\theta_k(\tau_k)\}/\{1-\widehat\theta_k(\tau_k)\}$.
For the win ratio, we replace $h$ in \eqref{eq:identification} by the pair of
indicators $I(h=1)$ and $I(h=-1)$, using the same weight for both.
Averaging this bivariate score as in \eqref{eq:ipcw} gives the estimated win
and loss probabilities at $\tau_k$; their ratio estimates the win ratio.
For either measure, the test statistic is the log-estimate divided by its
estimated standard error. Web Appendix~D gives the variance and covariance
across looks on the log scale.

\subsubsection{Restricted Net Win Time}\label{sec:restricted-wt}
In Example~\ref{ex:win-time}, the contrast in \eqref{eq:win-time} compares the states occupied at each time.
For a progressive disease, the transition times to successive stages determine the
state occupied at $t$. This permits estimation from the Kaplan--Meier
curves for those times \citep{mao2023}. In the general case,
we can estimate the RMT-IF estimand through the state occupation probabilities.

Specifically, let $\boldsymbol p_a(t)$ be the column vector of state occupation
probabilities $p_{ay}(t)=\Pr\{Y_a(t)=y\}$ over a finite state space.
Exploiting the independence between $Y_1(s)$ and $Y_0(s)$, we re-express
\eqref{eq:rmtif} as
\[
 \theta(t)=\int_0^t\sum_{y\succ y'}
 \{p_{1y}(s)p_{0y'}(s)-p_{0y}(s)p_{1y'}(s)\}\,\mathrm{d}s.
\]
Following \citet{buhler2025}, we can replace the state probabilities by their
estimates. This yields the plug-in estimator of $\theta(\tau_k)$ and 
its standardized version:
\begin{equation}\label{eq:aj-win-time}
 \widehat\theta_k(\tau_k)=\int_0^{\tau_k}\sum_{y\succ y'}
 \{\widehat p_{1k,y}(t)\widehat p_{0k,y'}(t)
   -\widehat p_{0k,y}(t)\widehat p_{1k,y'}(t)\}\,\mathrm{d}t,
 \qquad Z_k=\frac{\widehat\theta_k(\tau_k)}{\sqrt{\widehat V_{kk}}},
\end{equation}
where $\widehat p_{ak,y}(t)$ is a nonparametric estimator of $p_{ay}(t)$
based on the enrolled patients in arm $a$ at look $k$.

At each look, we estimate $p_{ay}(t)$ by the Aalen--Johansen method \citep{aalen_johansen1978}. At an observed transition time $s$,
let $\Delta\widehat{\boldsymbol\Lambda}_{ak}(s)$ denote the increment
in the estimated cumulative transition hazard matrix. Its off-diagonal
entries are the Nelson--Aalen increments for the corresponding transitions;
each diagonal entry is minus the sum of the other entries in its row.
Updating the empirical state proportions at baseline,
$\widehat{\boldsymbol p}_{ak}(0)$, at each successive transition time gives
\[
 \widehat{\boldsymbol p}_{ak}(t)=
\left[\prod_{0<s\le t}\{\boldsymbol I+\Delta\widehat{\boldsymbol\Lambda}_{ak}(s)\}\right]^{\mathsf T}\widehat{\boldsymbol p}_{ak}(0).
\]
Under \eqref{eq:independence}, with transitions observed through censoring and adequate follow-up through $\tau_k$, the Aalen--Johansen estimator consistently
estimates the state occupation probabilities \citep{dattassatten2001},
so the plug-in estimator $\widehat\theta_k(\tau_k)\to_{\mathrm p}\theta(\tau_k)$.

\subsection{Choice of Horizons}\label{sec:tau_k_choice}
Investigators may prespecify the horizons $\tau_1,\ldots,\tau_K$. However, it may be hard to anticipate whether enough patients will have been followed through each $\tau_k$ by look $u_k$. Alternatively, as in the restricted mean survival time
analysis of \citet{lu_tian2021}, we can choose $\tau_k$ based on the
follow-up available at each look. We prespecify the longest horizon of
clinical interest, $\tau_{\max}$, and a proportion $p\in(0,1)$.
At look $k$, we choose the longest horizon up to $\tau_{\max}$ that at
least a proportion $p$ of enrolled patients in each arm could have reached
by $u_k$, counting time since entry regardless of dropout:
\begin{equation}\label{eq:maturity}
 \widehat\tau_k=\sup\left\{0\le t\le\tau_{\max}:\;
 \min_{a\in\{0,1\}}n_{ak}^{-1}\sum_{i:R_{aki}=1}
 I(u_k-E_{ai}\ge t)\ge p\right\}.
\end{equation}
For example, with $p=0.25$ and $\tau_{\max}=24$ months, if a quarter of
enrolled patients could have reached 10 months in one arm and 14 months in
the other, we compare outcomes through 10 months. Rule~\eqref{eq:maturity}
depends only on entry dates, which are independent of the clinical outcomes
by \eqref{eq:independence}, so the horizon is uninformative of the emerging
treatment effect. Under the regularity conditions in Web Appendix~F, this choice preserves the asymptotic type I error
rate of the sequential tests.

\section{Stopping Boundaries for the Group Sequential Tests}\label{sec:sequential}
At look $k$ (calendar time $u_k$), we use the available follow-up to decide
whether to stop the trial. We compute the standardized statistic $Z_k$ from
whichever test was prespecified: \eqref{eq:shared-test} for shared-window
net benefit, \eqref{eq:ipcw} for restricted net benefit, or
\eqref{eq:aj-win-time} for restricted net win time. For a two-sided test,
we stop at the first look with $|Z_k|>c_k$. How should we choose
$c_1,\ldots,c_K$ so that, under the null hypothesis \eqref{eq:null}, the
probability of crossing a boundary at any of the $K$ looks is controlled at
$\alpha\in(0,1)$? To control this probability, we need the correlations
among $Z_1,\ldots,Z_K$ under the null.

\subsection{Estimating the Covariance across Looks}\label{sec:covariance}
At look $k$, the numerator of $Z_k$ is
\[
\widehat\theta_k=
\begin{cases}
 U_k,
   & \text{shared-window net benefit, \eqref{eq:shared-test};}\\[3pt]
 \widehat\theta_k(\tau_k),
   & \text{restricted net benefit by IPCW, \eqref{eq:ipcw};}\\[3pt]
 \widehat\theta_k(\tau_k),
   & \text{restricted net win time by Aalen--Johansen, \eqref{eq:aj-win-time}.}
\end{cases}
\]
Under $H_0$, each $\widehat\theta_k$ is centered at zero: exactly for $U_k$ by
Proposition~\ref{prop:null}, and asymptotically for the two restricted
estimators, which are consistent for $\theta(\tau_k)=0$.

For estimates of a common effect with the canonical covariance structure, the
asymptotic covariance between two estimates equals the asymptotic variance of
the later estimate \citep{tsiatis_davidian2025}. Here, the restricted
estimates may target different horizons, and rescoring earlier pairs and
refitting the censoring weights or state probabilities can change that
covariance. We thus estimate it robustly through each patient's
influence function \citep{lu_tian2021}.

\begin{proposition}\label{prop:linear}
 Under $H_0$ in \eqref{eq:null} and the regularity conditions in Web Appendix~A,
\[
 \widehat\theta_k
 =\sum_{a=0}^1n_{ak}^{-1}\sum_{i:R_{aki}=1}\phi_{ai}(u_k)
   +o_{\mathrm p}(n^{-1/2}),\qquad k=1,\ldots,K,
\]
where $n=n_0+n_1$ and $\phi_{ai}(u_k)$ has mean zero.
\end{proposition}
Across looks, the influence functions of patient $i$ in arm $a$ can be viewed
as an \emph{influence curve} $\phi_{ai}(u)$ evaluated at $u=u_1,\ldots,u_K$.
The covariance between looks $k$ and $l$ then depends on the products
$\phi_{ai}(u_k)\phi_{ai}(u_\ell)$ for patients enrolled by the earlier look.

The specific form of the influence curve $\phi_{ai}(u)$ depends on the test,
as derived in Web Appendix~C:
\begin{enumerate}
\item \textit{Shared-window net benefit} \eqref{eq:shared-test}. By the
Hoeffding decomposition, a patient's influence is the mean signed score
against patients in the opposite arm minus $U_k$ (Section~C.1).
\item \textit{Restricted net benefit} \eqref{eq:ipcw}. First apply the same
decomposition to the weighted scores with the censoring weights held fixed.
The functional delta method then adds the influence of estimating those
weights by the Kaplan--Meier estimator (Section~C.2).
\item \textit{Restricted net win time} \eqref{eq:aj-win-time}. Apply the
functional delta method first to the Aalen--Johansen product integral to
obtain the influence on the state probabilities, and then to the integrated
win--loss contrast as a functional of those probabilities (Section~C.3).
\end{enumerate}

In any case, let $\widehat\phi_{ai}(u)$ denote the estimate of $\phi_{ai}(u)$ obtained
by replacing unknown quantities with their estimates at look $u\in\{u_1,\ldots,u_K\}$. A
patient enrolled by $u_k$ remains enrolled at every later look, and one
who enrolls after $u_k$ has $\phi_{ai}(u_k)=0$. The covariance between
looks $k\le\ell$ is therefore estimated by
\begin{equation}\label{eq:V}
 \widehat V_{k\ell}:=\widehat{\Cov}(\widehat\theta_k,\widehat\theta_\ell)
 =\sum_{a=0}^1n_{ak}^{-1}n_{al}^{-1}
 \sum_{i:R_{aki}=1}\widehat\phi_{ai}(u_k)\widehat\phi_{ai}(u_\ell),
 \qquad 1\le k\le\ell\le K.
\end{equation}
With $l=k$, \eqref{eq:V} gives the estimated variance used in
$Z_k=\widehat\theta_k/\sqrt{\widehat V_{kk}}$.

\subsection{Spending the Type I Error across Looks}\label{sec:boundaries}
\begin{figure}
\centering
\includegraphics[width=454bp,trim=0 0 13bp 4bp]{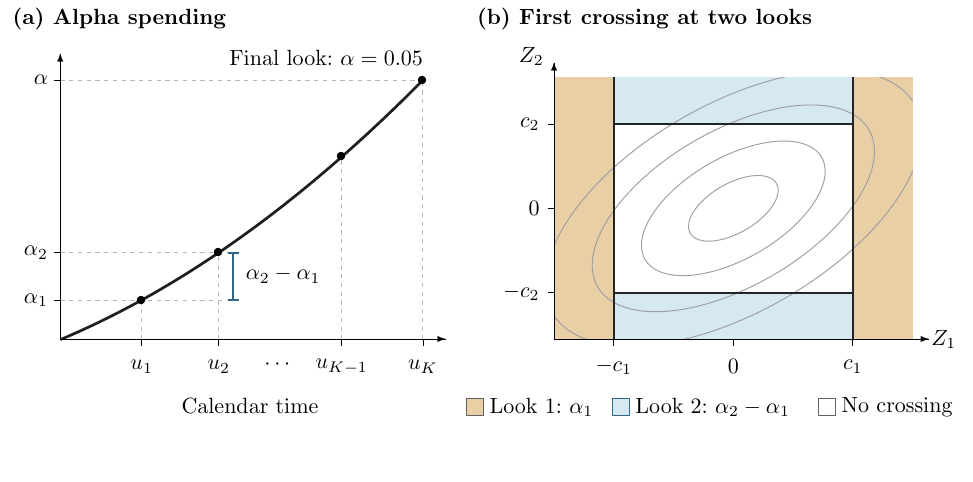}
\caption{Two-sided spending of $\alpha=0.05$. (a) Alpha spending
across $K$ looks. (b) Contours of the bivariate normal null density of
$(Z_1,Z_2)$ in a two-look example; $c_2$ is chosen so that the probability
of the region $\{|Z_1|\le c_1,\ |Z_2|>c_2\}$ is $\alpha_2-\alpha_1$.}
\label{fig:spending}
\end{figure}

Let $\alpha^*(s)$, $0\le s\le1$, be a prespecified nondecreasing spending
function with $\alpha^*(0)=0$ and $\alpha^*(1)=\alpha$ \citep{lan_demets1983}.
We index the looks by the fraction of elapsed calendar time, which is intuitive and can be fixed in the monitoring plan, rather than by statistical information, whose fractions no longer determine the correlations across looks without the canonical covariance structure. Thus, $\alpha_k=\alpha^*(u_k/u_K)$ is the cumulative probability of rejecting $H_0$ by look $k$, and the probability of first crossing at look $k$ is $\alpha_k-\alpha_{k-1}$, with $\alpha_0=0$. We assume positive spending increments at the planned looks.
Figure~\ref{fig:spending}(a) illustrates the allocation for $\alpha=0.05$.

The spending function determines how much of $\alpha$ is available at early
looks. The Pocock-type function $\alpha^*(s)=\alpha\log\{1+(e-1)s\}$ and the
O'Brien--Fleming-type function
$\alpha^*(s)=2[1-\Phi\{z_{1-\alpha/2}/\sqrt{s}\}]$, where $\Phi$ is the
standard normal distribution function and $z_q=\Phi^{-1}(q)$, approximate
the boundaries of \citet{pocock1977} and \citet{obrien_fleming1979}, respectively
\citep{lan_demets1983}. Halfway through the trial, at $s=1/2$,
they will have spent about $62\%$ and $11\%$ of $\alpha=0.05$, respectively. The
power family $\alpha^*(s)=\alpha s^r$ $(r\ge 1)$ of \citet{kim_demets1987} moves
between these behaviors as $r$ grows: $r=1$ resembles the Pocock boundaries,
$r=3$ resembles O'Brien--Fleming, and the quadratic choice $r=2$ spends
one quarter of $\alpha$ by $s=1/2$.

For two-sided sequential tests, the stopping boundaries $c_1,\ldots,c_K$
can be chosen recursively as follows
\citep{lu_tian2021,schoenfeld2022}.
\begin{enumerate}
\item At the first look, take $c_1=\Phi^{-1}(1-\alpha_1/2)$.
Stop and reject $H_0$ if $|Z_1|>c_1$; otherwise, continue.
\item At look $k=2,\ldots,K$, if no earlier boundary has been crossed,
keep $c_1,\ldots,c_{k-1}$ fixed and choose $c_k$ so that
\begin{equation}\label{eq:boundary}
 \Pr_{H_0}(|Z_1|\le c_1,\ldots,|Z_{k-1}|\le c_{k-1},\,|Z_k|>c_k)
 =\alpha_k-\alpha_{k-1}.
\end{equation}
The left-hand side is evaluated under the multivariate normal distribution
\begin{equation*}
 (Z_1,\ldots,Z_k)^{\mathsf T}
 \overset{\mathrm{approx.}}{\sim} \mathcal N_k(\mathbf 0, \widehat{\mathcal R}^{(k)}),
\end{equation*}
where
 $\widehat{\mathcal R}^{(k)}_{\ell\ell'}
 =\widehat V_{\ell\ell'}/\sqrt{\widehat V_{\ell\ell}\widehat V_{\ell'\ell'}}$
for $1\le \ell, \ell'\le k$, with $\widehat V_{\ell\ell'}=\widehat V_{\ell'\ell}$.
Since this probability decreases in $c_k$, bisection can easily find the boundary.
Stop and reject $H_0$ if $|Z_k|>c_k$. Otherwise, continue to the next look
or, if $k=K$, end the trial without rejecting $H_0$.
\end{enumerate}
Figure~\ref{fig:spending}(b) illustrates the idea for the first two looks.

\begin{theorem}\label{thm:monitor}
Under the conditions of Proposition~\ref{prop:linear}, assume positive
limiting variances for the $\sqrt n$-scaled estimates and a positive definite limiting correlation matrix. Under \eqref{eq:null},
the boundaries in \eqref{eq:boundary} satisfy
\[
 \Pr_{H_0}(|Z_k|>c_k\text{ for some }k=1,\ldots,K)\longrightarrow\alpha \quad\text{as } n\to\infty.
\]
For either restricted test, the result holds whether the horizons are
prespecified or selected by \eqref{eq:maturity}, the latter under the
regularity conditions in Web Appendix~F.
\end{theorem}
In the limit, the trial stops at look $k$ under $H_0$ with probability
$\alpha_k-\alpha_{k-1}$, so the probability of crossing at any look is
$\sum_{k=1}^K(\alpha_k-\alpha_{k-1})=\alpha$, because the estimated
correlations in \eqref{eq:boundary} are consistent; Web Appendix~E gives the proof. It also
gives a rule for skipping a look when the boundary cannot be computed
reliably, for example, because of insufficient follow-up, a zero estimated
variance or a singular estimated correlation matrix. The same limit holds
if the probability of skipping any look tends to zero.

For the two-sided test in \eqref{eq:boundary}, crossing the upper boundary
favors treatment and crossing the lower boundary favors control. If the
trial may stop early only for treatment benefit but the final test is
two-sided, we use the same estimated correlations and stop at interim look
$\ell<K$ if $Z_\ell>c_\ell$, where $c_1,\ldots,c_{K-1}$ are chosen recursively so that
\[
 \Pr_{H_0}(Z_1\le c_1,\ldots,Z_{\ell-1}\le c_{\ell-1},\,Z_\ell>c_\ell)
 =\alpha_\ell-\alpha_{\ell-1},\qquad \ell=1,\ldots,K-1.
\]
At the final look, we reject $H_0$ if $|Z_K|>c_K$, where
\[
 \Pr_{H_0}(Z_1\le c_1,\ldots,Z_{K-1}\le c_{K-1},\,|Z_K|>c_K)
 =\alpha-\alpha_{K-1}.
\]
If an interim look is skipped, the remaining spending is calculated from the
last completed look, as described in Web Appendix~E.

\section{Simulation Studies}\label{sec:simulation}
\subsection{Design}
We assessed type I error across looks and compared power, enrollment and trial duration under sequential monitoring and a fixed-sample test. Trials used equal allocation and planned sample sizes of $n=400$, $800$ and $1{,}200$. Uniform entry over 36 months, independent of clinical outcomes, gave enrollment rates of 11.1, 22.2 and 33.3 patients per month, respectively. We scheduled looks at months 18, 30, 42 and 60. We set the maximum horizon at $\tau_{\max}=24$ months, the minimum potential follow-up at the final look, attained by a patient entering when accrual closes at month 36.

Each patient had a gamma frailty $\xi$ (shape and rate 2), shared across their death and hospitalization processes. Given $\xi$ and arm $a$ (0 for control, 1 for treatment), we generated an exponential death time with monthly hazard $0.012\,\xi\rho^a$ and an independent Poisson process with monthly rate $0.06\,\xi\rho^a$ for hospitalizations before death. At a given frailty, $\rho$ is thus the treatment-to-control ratio for both the death hazard and the mean hospitalization count over equal time alive. We used $\rho=1$ under the null and $0.90$, $0.80$, $0.70$ and $0.60$ under the alternatives. In both arms, we generated independent exponential dropout times such that, in the absence of death, 20\% of patients would drop out by 24 months of follow-up.

We applied the tests for shared-window net benefit \eqref{eq:shared-test}, restricted net benefit \eqref{eq:ipcw} and restricted net win time \eqref{eq:aj-win-time}. Both net benefit tests used the first two tiers of Example~\ref{ex:win-loss}, comparing survival and then hospitalization count. For net win time, the states from best to worst were alive with zero, one or at least two hospitalizations, followed by death. The shared-window test used all common follow-up. The restricted tests used rule~\eqref{eq:maturity} with $p=0.60$ and $\tau_{\max}=24$ months.

Cumulative two-sided spending at the four looks was set to $(0.002,0.010,0.025,0.050)$, that is, 4\%, 20\% and 50\% of the total $\alpha$ at the three interim looks, with no futility stopping. This spends conservatively early, between the quadratic and O'Brien--Fleming-type functions of Section~\ref{sec:boundaries}. As comparators, fixed-sample tests used the same simulated trials with all $n$ patients enrolled and followed to month 60, whether or not the sequential test had stopped early, and applied the corresponding test once at the two-sided 5\% level. We averaged enrollment and calendar time at stopping over all trials. At each sample size, we assessed type I error in 5,000 null trials and compared power, enrollment and duration in 1,000 trials at each value of $\rho$.

\subsection{Results}
\begin{figure}\centering
\includegraphics[width=444bp]{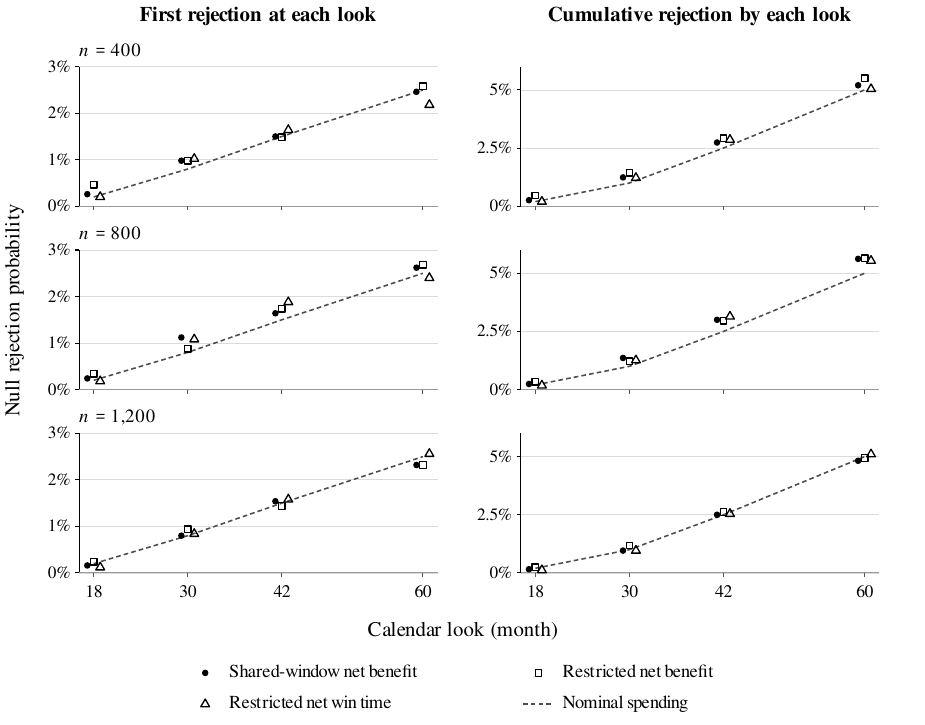}
\caption{Percentages of the 5,000 null trials at each sample size that first reject at each look (left) or reject by that look (right).}\label{fig:sim-error}
\end{figure}

Across the three sample sizes and tests, cumulative rejection ranged from 4.82\% to 5.64\% at the final look (Figure~\ref{fig:sim-error}). 
Rejection at each look also followed the planned spending of 0.20\%, 0.80\%, 1.50\% and 2.50\%, staying within 0.4 percentage points.

\begin{figure}\centering
\includegraphics[width=444bp]{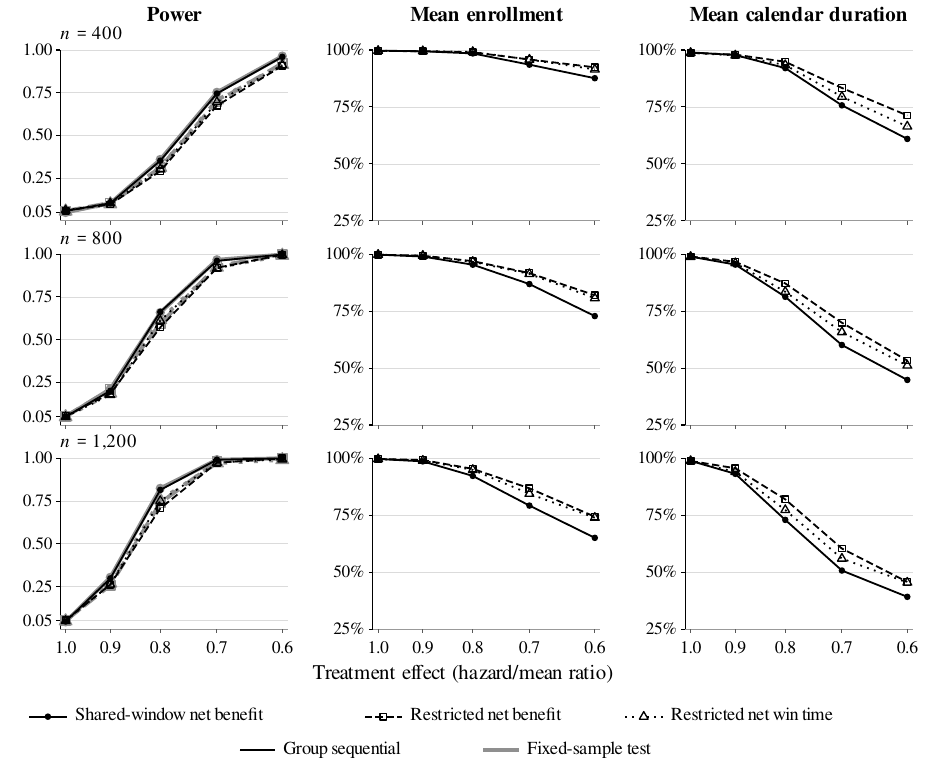}
\caption{Power, mean enrollment (\% of planned sample size) and mean duration (\% of 60 months) for the sequential and fixed-sample designs in the same 1,000 trials per sample size and treatment effect $\rho$.}\label{fig:sim-resources}
\end{figure}

Figure~\ref{fig:sim-resources} shows power, mean enrollment and mean trial duration as functions of $\rho$. Power increases with stronger effects and larger samples. Across all tests and alternatives, power with sequential monitoring is similar to that of a fixed-sample test (left column). This comparison depends on the spending function; more aggressive early spending, such as Pocock-type, would cost more power. Shared-window net benefit generally has slightly higher power at intermediate effects. This may reflect its use of each pair's full shared follow-up, which can extend beyond the horizon of the restricted tests.

On the other hand, savings in enrollment and duration grow as $\rho$ decreases (Figure~\ref{fig:sim-resources}, middle and right columns). With $n=800$,
for example, trials monitored by shared-window net benefit enroll a mean of 763 patients and last 48.8 months on average at $\rho=0.80$. At $\rho=0.60$, these fall to 583 patients and 26.9 months. At this stronger effect, enrollment savings rise from 12.4\% to 34.9\% and duration savings from 39.0\% to 60.8\% as $n$ increases from 400 to $1{,}200$.

With stronger effects, trials more often stop while recruitment is still open, reducing both enrollment and duration (Table~\ref{tab:sim-stopping}). For shared-window net benefit with $n=800$, for example, the proportion stopping by month 30 rises from 1.1\% under the null to 19.5\% at $\rho=0.80$ and 90.6\% at $\rho=0.60$. At $\rho=0.80$, a further 27.1\% stop at month 42, saving 18 months of follow-up after enrollment is complete.

Web Appendix~G explores early boundary crossings in smaller trials, other dropout rates, and the addition of a biomarker as a third comparison tier.

\begin{table}
\caption{Percentage of trials stopping by month 30 and mean percentage reductions in enrollment and duration over 1,000 trials per setting.}\label{tab:sim-stopping}
\vspace{5pt}\centering\footnotesize
\setlength{\tabcolsep}{1.2pt}
\begin{tabular*}{\linewidth}{@{\extracolsep{\fill}}r@{\hspace{5pt}}r@{\hspace{6pt}}rrr@{\hspace{4pt}}rrr@{\hspace{4pt}}rrr@{}}
\toprule
& & \multicolumn{3}{c}{Shared window} & \multicolumn{6}{c}{Restricted time} \\
\cmidrule(lr){3-5}\cmidrule(l){6-11}
& & \multicolumn{3}{c}{Net benefit} & \multicolumn{3}{c}{Net benefit} & \multicolumn{3}{c}{Net win time} \\
\cmidrule(lr){3-5}\cmidrule(lr){6-8}\cmidrule(l){9-11}
$n$ & \shortstack[r]{Hazard/\\mean ratio} & \shortstack[r]{Stop\\by mo. 30} & \shortstack[r]{Enrollment\\saved} & \shortstack[r]{Duration\\saved} & \shortstack[r]{Stop\\by mo. 30} & \shortstack[r]{Enrollment\\saved} & \shortstack[r]{Duration\\saved} & \shortstack[r]{Stop\\by mo. 30} & \shortstack[r]{Enrollment\\saved} & \shortstack[r]{Duration\\saved} \\
\midrule
400 & 1.00 & 1.0 & 0.3 & 1.0 & 1.3 & 0.4 & 1.3 & 1.4 & 0.3 & 1.3 \\
 & 0.80 & 7.1 & 1.5 & 8.0 & 4.6 & 1.0 & 5.2 & 4.9 & 0.8 & 6.6 \\
 & 0.60 & 56.2 & 12.4 & 39.0 & 35.5 & 7.6 & 28.7 & 41.8 & 8.5 & 33.6 \\
\addlinespace[5pt]
800 & 1.00 & 1.1 & 0.2 & 1.1 & 0.9 & 0.3 & 1.0 & 1.2 & 0.2 & 1.2 \\
 & 0.80 & 19.5 & 4.6 & 18.7 & 13.0 & 3.1 & 12.9 & 14.8 & 3.4 & 16.5 \\
 & 0.60 & 90.6 & 27.2 & 55.2 & 72.6 & 18.0 & 46.7 & 77.2 & 19.3 & 48.9 \\
\addlinespace[5pt]
1,200 & 1.00 & 1.3 & 0.3 & 1.1 & 1.1 & 0.2 & 1.2 & 1.3 & 0.3 & 1.2 \\
 & 0.80 & 31.8 & 7.7 & 27.0 & 20.6 & 4.6 & 18.0 & 23.9 & 5.1 & 22.7 \\
 & 0.60 & 98.5 & 34.9 & 60.8 & 90.8 & 25.6 & 54.3 & 90.6 & 26.1 & 54.5 \\
\bottomrule
\end{tabular*}
\end{table}

\section{Real-World Examples}\label{sec:application}
For illustration, we applied the methods retrospectively to two NIH-funded clinical trials, evaluating each test as a separate monitoring plan.
\subsection{The ACTG 320 Trial}
AIDS Clinical Trials Group Study 320 (ACTG 320) randomized patients with advanced HIV infection to two nucleoside analogues with or without indinavir \citep{hammer1997actg320}. The primary endpoint was time to the first AIDS-defining illness or death. At the second interim review, 33 patients in the indinavir group and 63 in the control group had reached this endpoint (hazard ratio 0.50, 95\% confidence interval 0.33 to 0.76, $P=0.001$), and the trial stopped for efficacy.

The public data include treatment assignment and follow-up for 1,151 patients. Because individual entry dates were unavailable, we randomly allocated patients to evenly spaced entry times over 52 weeks, independently of treatment and outcomes. We retained the recorded times from entry to events and censoring. At weeks $u_k=16$, 32, 48, 64, and 84, we used the follow-up then available through $\tau_k=8$, 16, 24, 32, and 32 weeks, respectively, that is, half the elapsed calendar time up to a maximum of 32 weeks. Each pair's shared window ended at the earlier of its common follow-up and $\tau_k$. Each test used two-sided Kim--DeMets bounds with quadratic spending, $\alpha_k=0.05(u_k/84)^2$.

We specified the hierarchical endpoint as overall survival followed by time to the first AIDS-defining illness, with later onset preferred. For restricted net win time, we ranked the three states from best to worst as alive without an AIDS-defining illness, alive after such an illness, and dead. At the 16-week look, the indinavir arm had no patient under observation in the post-illness state from day 46 to the 56-day horizon. We set outgoing transition increments from that state to zero over this interval.

\begin{figure}\centering
\includegraphics[width=444bp]{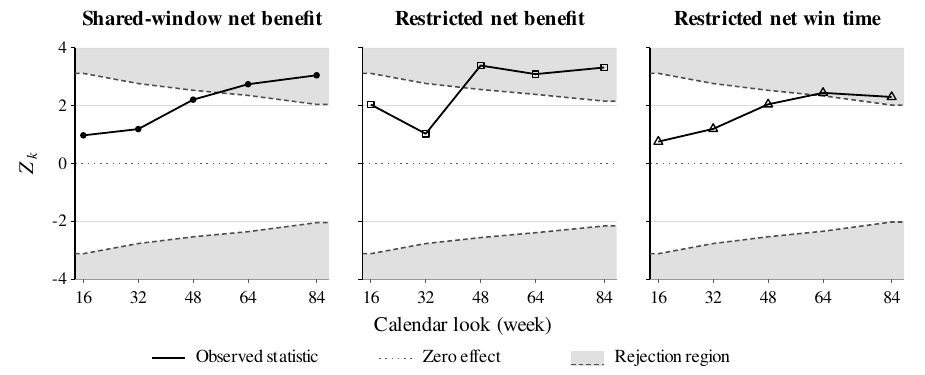}
\caption{Observed $Z$ statistics at the five planned looks in ACTG 320. Shading indicates the two-sided rejection regions.}\label{fig:actg-monitoring}
\end{figure}

The restricted net benefit test first crossed its efficacy boundary at week $u_3=48$ ($Z_3=3.39$, boundary $c_3=2.56$). At that look, 445 of the 1,064 enrolled patients had a complete history through the $\tau_3=24$-week horizon. The estimated probability of an indinavir win exceeded that of a control win by 7.82 percentage points (Table~\ref{tab:actg-monitoring}). Under the illustrative schedule, stopping at week 48 would have required 87 fewer patients (7.6\%) and shortened the trial by 36 weeks (42.9\%). The shared-window net benefit and restricted net win time tests both first crossed at $u_4=64$ weeks (Figure~\ref{fig:actg-monitoring}). Accrual was complete by then, and either procedure would have shortened the trial by 20 weeks (23.8\%) with all 1,151 patients enrolled.

\begin{table}
\caption{Enrollment, follow-up, and group sequential tests under the illustrative ACTG 320 accrual schedule. Follow-up percentages use all enrolled patients. A history is complete if death occurs by $\tau_k$ or follow-up reaches $\tau_k$. Bold marks the first crossing for each test.}\label{tab:actg-monitoring}
\vspace{5pt}\centering\small
\begin{tabular*}{\linewidth}{@{\extracolsep{\fill}}lrrrrr@{}}
\toprule
 & \multicolumn{5}{c}{Calendar look (week)} \\
\cmidrule(lr){2-6}
 & 16 & 32 & 48 & 64 & 84 \\
\midrule
Enrolled, $n$ & 356 & 710 & 1,064 & 1,151 & 1,151 \\
With positive follow-up, $n$ & 353 & 707 & 1,060 & 1,151 & 1,151 \\
Median follow-up (days) & 55 & 102.5 & 140 & 203 & 257 \\
Horizon $\tau_k$ (weeks) & 8 & 16 & 24 & 32 & 32 \\
Observed through $\tau_k$ (\%) & 49.7 & 45.9 & 40.9 & 42.6 & 67.9 \\
History complete by $\tau_k$ (\%) & 50.0 & 46.5 & 41.8 & 44.1 & 69.6 \\
\addlinespace
\multicolumn{6}{@{}l}{Shared-window net benefit (percentage points)} \\
\quad $U_k$ & 1.03 & 1.34 & 2.30 & 3.69 & 4.36 \\
\quad $Z_k$ & 0.97 & 1.19 & 2.21 & \textbf{2.74} & 3.05 \\
\quad $c_k$ & 3.12 & 2.77 & 2.53 & 2.36 & 2.05 \\
\addlinespace
\multicolumn{6}{@{}l}{Restricted net benefit (percentage points)} \\
\quad $\widehat\theta_k$ & 4.72 & 2.40 & 7.82 & 7.65 & 6.71 \\
\quad $Z_k$ & 2.04 & 1.03 & \textbf{3.39} & 3.09 & 3.32 \\
\quad $c_k$ & 3.12 & 2.77 & 2.56 & 2.39 & 2.16 \\
\addlinespace
\multicolumn{6}{@{}l}{Restricted net win time (days)} \\
\quad $\widehat\theta_k$ & 0.40 & 1.43 & 3.51 & 5.98 & 5.54 \\
\quad $Z_k$ & 0.76 & 1.20 & 2.05 & \textbf{2.45} & 2.30 \\
\quad $c_k$ & 3.12 & 2.77 & 2.53 & 2.34 & 2.02 \\
\bottomrule
\end{tabular*}
\end{table}

\subsection{The TOPCAT Trial}
The Treatment of Preserved Cardiac Function Heart Failure with an Aldosterone Antagonist trial (TOPCAT) randomized 3,445 patients to spironolactone or placebo. For the primary composite of cardiovascular death, aborted cardiac arrest, or heart-failure hospitalization, \citet{pitt2014topcat} reported a hazard ratio of 0.89 ($P=0.14$).

We specified the hierarchical endpoint as all-cause death followed by time to the first heart-failure hospitalization. Under an illustrative accrual schedule (Web Appendix~H), the shared-window net benefit test first crossed in favor of spironolactone at month $u_4=72$ ($Z_4=2.26$, boundary $c_4=2.24$). Restricted net win time crossed only at the final look ($u_K=84$ months), and restricted net benefit stayed within its boundaries at all five looks (Web Table~3 and Web Figure~1). Stopping at month~72 would have shortened the trial by 12 months (14.3\%), with all 3,445 patients already enrolled.

\section{Discussion}\label{sec:discussion}
We have developed a general, influence function-based approach to
interim analyses of pairwise treatment effects. The framework accommodates staggered entry, censoring, and reversals in pairwise comparisons as follow-up accrues. Beyond the usual shared-window tests, it covers time-restricted tests whose statistics estimate a well-defined effect at a common horizon, which can lengthen as follow-up matures: restricted net benefit by IPCW \citep{dong2020,cui2025} and restricted net win time from state occupation probabilities \citep{mao2023,buhler2025}. As a byproduct, our use of Aalen--Johansen estimates extends net win time, the restricted mean time in favor of treatment (RMT-IF) of Section~\ref{sec:effects}, to nonprogressive processes, such as repeated transitions between home and hospital.

We use robust covariance across looks to set stopping boundaries for the original statistics, as in sequential analyses of restricted mean survival time \citep{lu_tian2021} and shared-window Finkelstein--Schoenfeld comparisons \citep{schoenfeld2022}. The same covariance could instead combine successive estimates of a common effect with variance-minimizing weights \citep{vanlancker2025}, but this presumes that effect is estimable at every look. A time-restricted effect at a distant horizon is not estimable early, when follow-up is short, so we let the horizon grow with follow-up~\eqref{eq:maturity}. The looks then target different effects, and we monitor the original estimates, each interpretable at its own horizon.

The IPCW estimator of restricted net benefit uses only pairs observed through the first death or the horizon, discarding those censored before their comparison is settled. Working-model-based augmentation, which predicts a censored pair's conditional win or loss from the patients' partial trajectories, could recover this information and increase efficiency, and hence power, at a given horizon. Because the augmented estimator is again asymptotically linear, its covariance across looks follows from the same influence-function approach, so the sequential tests extend with little modification.

A trial could also stop for futility if, given the interim data and a specified alternative, the conditional probability of demonstrating efficacy by the final look is small \citep{lachin2005futility}. With a nonbinding rule, we can calibrate the efficacy boundaries as if the trial could continue past any futility crossing. The data monitoring committee may then stop or continue while preserving type I error control. With a binding rule, the calculation should exclude paths that have already crossed a futility boundary. This may permit a less stringent efficacy boundary, provided the trial follows the futility stopping rule.

If the time-restricted effect has a common horizon estimable at every interim look, each look performs repeated inference on the same effect $\theta(\tau)$. In such cases, repeated confidence intervals can be constructed by inverting the sequential tests at candidate values of that effect \citep{jennison_turnbull2000,lu_tian2021}. When the horizon instead grows with follow-up, the looks target the distinct effects $\theta(\tau_1),\ldots,\theta(\tau_K)$, and interval estimation requires their simultaneous coverage. Calibrating the intervals from the joint distribution of the estimates, each centered at its own effect, would let investigators report the interval for the horizon used at the stopping look.

\section*{Data availability}
The \textsf{R} package \texttt{multipleOutcomes} provides the ACTG 320 data as \texttt{actg}. TOPCAT data are available by request from the National Heart, Lung, and Blood Institute's BioLINCC repository. The analyses use the \textsf{R} package \texttt{gpcseq}.

\section*{Supplementary material}
Web Appendices, Tables, and Figures referenced in Sections~\ref{sec:estimation}--\ref{sec:application}, and the \textsf{R} code for the simulations and both examples, with the public ACTG 320 data and mock TOPCAT data, are available from the authors.

\end{document}